\documentclass[conference]{IEEEtran}
\IEEEoverridecommandlockouts
\usepackage{array}
\usepackage{graphicx}
\usepackage{xcolor}
\usepackage[hyphens]{url}
\usepackage{cite}
\usepackage[colorlinks=true,allcolors=blue!60!black]{hyperref}
\begin{document}

\title{{\fontsize{24}{27.9}\selectfont Connected Physical AI Systems: Why Robots at Scale Need Beyond 6G Wireless}}

\author{\IEEEauthorblockN{Haris Gacanin, \IEEEmembership{Fellow, IEEE}, Chair for Distributed Signal Processing, RWTH Aachen University}}

\maketitle
\thispagestyle{plain}
\pagestyle{plain}

\begin{abstract}
Physical artificial intelligence (Physical AI) systems, in which learned models perceive, reason and act through robots and machines, are moving from research laboratories to industrial applications. Their models are too large and power-hungry to run entirely on battery-powered heterogeneous autonomous guided vehicles (hAGVs), yet their control loops are too time-critical to depend on a remote server over an unreliable link. In this vision paper, we argue that beyond-6G (B6G) radio access technologies, which integrate communications, sensing and computing, are the key enablers of distributed and fully connected Physical AI systems. We identify four limitations of today's Physical AI systems: deterministic connectivity, spatio-temporal sensing alignment, computing efficiency, and teaching and training in real time. We use examples of the future construction and production sites to discuss these limitations and outline interconnected B6G wireless research directions: deterministic connectivity in real time with connected embodied sensing and computing, embodied on-device and edge learning, and spatial computing for Physical AI.
\end{abstract}


\section{Introduction}\label{sec:intro}
Physical artificial intelligence (Physical AI) is a system that senses, reasons and acts in the physical world. Today, each robot or vehicle typically runs its own Physical AI system independently. In cooperative robotics \cite{Park2025Impedance}, however, machines and humans work together on a predefined task, such as carrying one beam from A to B, or bricklaying. We expect future tasks to change over time (i.e., minutes or hours). Physical AI systems of different industries will also connect: a construction site can order a part it needs, or will need, from a production hall that builds and ships it. Recent progress in Physical AI comes from foundation models for robots, where vision-language-action (VLA) models map camera images and an instruction directly to robot actions \cite{Brohan2023RT2,Black2024pi0}. Here, world models at the edge predict how a scene will evolve when a robot acts in it \cite{Nvidia2025Cosmos}. Physical AI is now moving from few machines to fleets with more than five million industrial robots operating worldwide, and a record 603,000 being installed in 2025 \cite{ATT2026Readiness}. Importantly, heterogeneous autonomous guided vehicles (hAGVs), such as wheeled, tracked and legged robots and drones, share one site and one network, and differ not only in form but also in processing power, memory and radio access capabilities.

\begin{figure}[!t]
  \centering
  \includegraphics[width=\linewidth]{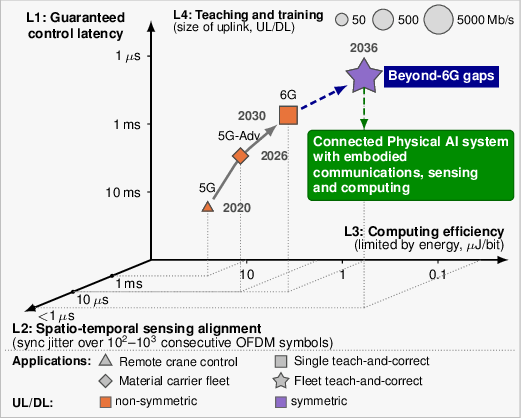}
  \caption{Requirements of Physical AI applications along the four limitations (L1)--(L4), from 6G to B6G. The three axes with the marker size and color correspond to the core limitations of Physical AI systems described in Sect.~\ref{sec:challenges}.}
  \label{fig:requirements}
\end{figure}

At fleet scale, the central design question is where the communications, computing, and sensing run: (1) embedded on the hAGV, (2) at the network edge or (3) in the cloud. Vendors across the Physical AI stack, from chip makers to network providers, offer three observations \cite{Ambient2026Cloud,Caton2026Beyond}. First, cloud-dependent architectures do not scale. Quantity of sensor data is too large and latency grows too high, while the energy cost becomes too unpredictable. hAGVs must therefore capture, compute and infer locally and transmit only what is relevant \cite{Ambient2026Cloud}. Second, on-board hAGV hardware limits what a machine can do, so vendors offload work to the edge and cloud. We propose that the hAGV fleet also shares computing resources, among the hAGVs and with the edge. Third, workloads move between hAGVs, edge and cloud as communication links and tasks change in time. Key performance indicators that define each part in isolation, such as link throughput or edge inference speed, thus no longer tell whether the application meets its end-to-end requirements. Therefore, the connectivity infrastructure must keep the latency, reliability and throughput targets of each Physical AI systems' computing tasks even while radio channels, hAGV positions and network load change \cite{Caton2026Beyond}. Network operators report the same pattern \cite{ATT2026Readiness}: a city traffic-safety agent, tested at six intersections, would analyze about 16 petabytes of video a year when scaled to 220, but send only a few hundred gigabytes of decisions. Such a ratio places the AI computing at the network edge and makes connectivity part of the Physical AI system's operating environment rather than a pre-defined communication link between devices.

Fig.~\ref{fig:requirements} summarizes the limitations of the B6G connected Physical AI systems with respect to communications, sensing and computing, which we examine as follows:
\begin{description}
\item[\textbf{(L1)}] \textbf{Deterministic Connectivity} (Sect.~\ref{sec:ch-comm}): Today's radio access delivers average performance, not a guaranteed control latency (a worst-case bound on the delay of every control message), so a fleet sharing one uplink cannot be guaranteed 1--10~ms at 99.9999\% reliability. The control loops of hAGVs are too time-critical to depend on a cloud server over an unreliable link;
\item[\textbf{(L2)}] \textbf{Spatio-Temporal Sensing Alignment} (Sect.~\ref{sec:ch-sensing}): Without external positioning, the radio access network must locate hAGVs with centimeter accuracy \cite{BinShafi2026IEICE} and keep their radios and sensors synchronized within 1~$\mu$s, a fraction of one orthogonal frequency-division multiplexing (OFDM) symbol, across hundreds to thousands of consecutive OFDM symbols \cite{Gacanin2026VTM};
\item[\textbf{(L3)}] \textbf{Computing Efficiency} (Sect.~\ref{sec:ch-computing}): Within its energy budget, no battery-powered hAGV can host VLA and world models with billions of parameters \cite{Brohan2023RT2,Black2024pi0}, yet inference split between hAGV and edge must keep pace with control loops that issue a new command every 20~ms (50~Hz) \cite{Black2024pi0}; and
\item[\textbf{(L4)}] \textbf{Teaching and Training in Real Time} (Sect.~\ref{sec:ch-learning}): Today's radio access cannot deliver gigabit-per-second symmetric throughput \cite{Gacanin2026VTM}, yet immersive teaching of an hAGV streams about 3.3~Gb/s per extended reality (XR) view and haptics, while its teleoperation commands must arrive within 1~ms \cite{Gacanin2026VTM,3GPP22104}.
\end{description}

\begin{figure}[!t]
  \centering
  \includegraphics[viewport=0 0 251.955 157.795]{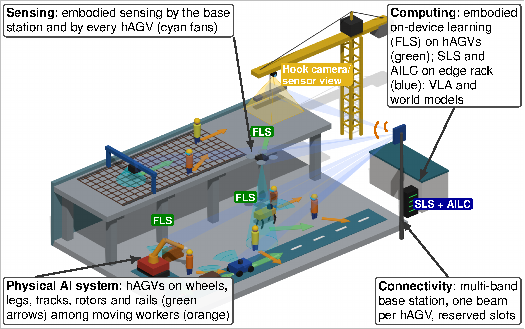}
  \caption{Fully connected Physical AI systems on a construction site.}
  \label{fig:vision}
\end{figure}

\subsection{An Example of Construction Physical AI System}\label{sec:example}
Imagine a high-rise construction site in 2036 (Fig.~\ref{fig:vision}), where hAGV fleets and humans collaborate. Before the first worker arrives, the site's edge server has compared last night's drone scan with the building information model (BIM) and plans the day. A wheeled layout robot prints the floor plan of the next level onto the fresh slab. A tracked robot with computer vision lays bricks along the printed lines, finds pick and place positions in real time even for non-uniform bricks \cite{Fingrut2024Brick}. A rail-mounted gantry ties the rebar mesh of the upper deck. A legged robot walks the floors and scans the progress, a drone surveys the facade, and a small carrier brings material where it is needed. When the edge foresees that the next level will need custom window frames, it orders them from a production hall (Sect.~\ref{sec:example-study}). The tower crane is run by an operator in a cabin on the ground who watches live video from a camera on the hook trolley that views the load from above. Workers safely move among all of these machines.

\looseness=-1
None of these hAGVs was programmed specifically for this building. hAGVs that must adapt on the spot, such as the bricklaying robot, the legged scanner and the drone, run embodied on-device learning through a fast learning system (FLS) as a compact model that reacts within milliseconds. Large models that understand the site and its plan run as a slow learning system (SLS) on the edge rack and learn from the whole fleet every day. Both of these learning systems are coordinated by an AI-programmable learning controller (AILC), which decides which model to utilize, where tasks are executed and how data flows \cite{BinShafi2026IEICE}. When the bricklaying robot meets a wall opening it has never seen, it stops and asks for help. Then, a foreman teaches the move once through a Physical AI cyber-physical interface, and by the next morning every bricklaying robot on the site has learned it.

The site has no cables and no external positioning between its concrete floors. A multi-band base station beside the slab serves every hAGV with its own beam, delivers each control command within its guaranteed control latency, and locates hAGVs and workers by sensing (Fig.~\ref{fig:vision}). In this example, every hAGV senses with its own radio for its own task, computes on what it senses, and shares only the result. Therefore, 6G integrated sensing and communication (6G-ISAC) \cite{Liu2022ISAC} transforms into connected embodied sensing and computing (eISAC), distributed across the fleet. When a worker walks under the crane's load, the Physical AI system sees it and pauses the slew before the operator could react.

Now imagine the same site without this intelligent radio fabric. When one hAGV reports a fault, every nearby machine correctly starts streaming video, the shared uplink saturates, and the crane's control commands wait behind video. Every machine does the right thing on its own, but the site as a whole fails its expected performance. The edge should instead let one hAGV stream while the rest send only metadata. Table~\ref{tab:usecases} summarizes how the work on this site splits between hAGV, edge and radio access connectivity.

\begin{table*}[!t]
  \caption{The Construction Site of 2036: How the Work Splits Between hAGV, Edge and Radio Access}
  \label{tab:usecases}
  \centering
  \footnotesize
  \renewcommand{\arraystretch}{1.15}
  \begin{tabular}{|p{0.17\textwidth}|p{0.24\textwidth}|p{0.25\textwidth}|p{0.24\textwidth}|}
    \hline
    \textbf{Task} & \textbf{On the hAGV (embodied on-device learning, FLS)} & \textbf{At the edge (slow learning, SLS)} & \textbf{Radio access and sensing} \\ \hline
    Build from the BIM & Layout printing, bricklaying, rebar tying & Plans the day; flags where scans deviate from the BIM & Tasks and position corrections; radio positioning where nothing else reaches \\ \hline
    Scan the progress & Legged robot and drone send changed frames, one point per voxel & Learns what normal looks like; asks for full scans on change & A small share of the raw sensor traffic; full detail on change \\ \hline
    Teach once, learn from every correction & Executes the learned move; asks for help when unsure & Learns from demonstrations and takeovers by foreman; updates the fleet & Demonstration video and teleoperation; takeovers as bulk \\ \hline
    Run the crane from the ground & Hook and trolley cameras; crane control loop & Tracks workers; pauses the slew when someone is under the load & Control in reserved slots; video up the mast; sensing locates workers \\ \hline
    Many hAGVs on one slab, through blockage & Keeps its own control loop & Admits a new hAGV only if all control latencies still hold & Own beam and slots per hAGV; sensing steers the beam; duplicate link \\ \hline
  \end{tabular}
\end{table*}

\subsection{Technology Vision}\label{sec:vision}
The industry reports \cite{Ambient2026Cloud,Caton2026Beyond,ATT2026Readiness} and the construction example above point out that the connected Physical AI system at fleet scale is a problem of fully integrated communications, sensing and computing, not only of robot models. Today's networks connect people and things, while treating computing as an application and sensing as a separate system \cite{Gacanin2026VTM}. In this vision, the loop in which an hAGV senses, a model learns and the hAGV acts is closed across the hAGV, the radio access and the edge (Fig.~\ref{fig:vision}). Here, B6G technologies serve this loop as one fabric: (1) Deterministic links deliver every control message within a guaranteed control latency; (2) eISAC lets the radio and the hAGVs locate and track hAGVs, machines and people; (3) Hybrid AI computing places embodied on-device learning, realized by the FLS, on the hAGV and SLS at the edge, under an AILC that steers communication and computing together \cite{BinShafi2026IEICE}.

\subsection{Goals of This Article}\label{sec:goals}
This article examines how B6G communications, sensing and computing are designed together so that fleets of hAGVs operate in a connected Physical AI system. Building on the concept of AI-programmable wireless connectivity in \cite{Gacanin2026VTM}, we expand in three directions:
\begin{itemize}
\item In Sect.~\ref{sec:challenges}, we discuss the technology limitations of Physical AI systems related to communications, sensing, and computing.
\item We propose B6G research directions in Sect.~\ref{sec:directions} related to deterministic connectivity, eISAC, embodied on-device and edge learning, and spatial computing.
\item In Sect.~\ref{sec:immersive}, we present a production example with spatial computing and connectivity architectures for Physical AI system.
\end{itemize}

\begin{figure*}[!t]
  \centering
  \includegraphics[viewport=0 0 514.134 212.817]{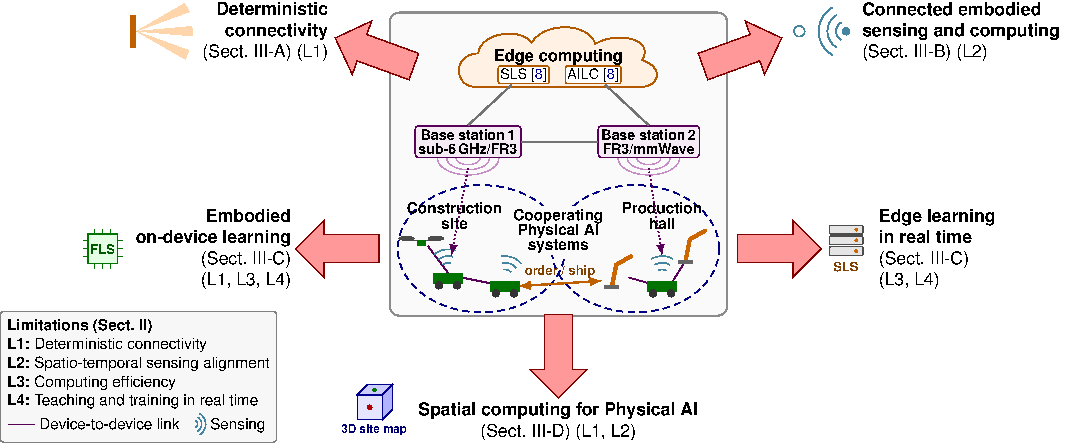}
  \caption{Technology enablers for fully connected Physical AI systems with each research direction (Sect.~\mbox{\ref{sec:rd-connectivity}--D}) labeled to the limitations (L1)--(L4) it addresses.}
  \label{fig:enablers}
\end{figure*}

\section{Connected Physical AI Technology Limitations (L1)--(L4)}\label{sec:challenges}
\subsection{Deterministic Connectivity in Real Time}\label{sec:ch-comm}
An hAGV runs nested loops that set the limit (L1) of Fig.~\ref{fig:requirements}. For example, reflexes such as emergency stops within milliseconds, skills such as grasping within tens of milliseconds, fleet tasks such as route planning over seconds, and learning over minutes to days. These nested loops define three classes of wireless traffic, which we call task-aware flows. Control traffic, such as motion and teleoperation commands, emergency stops and interlocks, must arrive within its guaranteed control latency. This is because a motion command that arrives late makes the hAGV execute an outdated move. Today this guaranteed control latency is 1--10~ms at a reliability of 99.9999\% for up to 2,000 mobile robots per km\textsuperscript{2}, and 1.7--5~ms when 2 to 8 robots carry one work piece \cite{3GPP22104}. We expect that B6G connected Physical AI systems will push the latency toward microseconds to support the ability to hold, stabilize, and control objects. Sensor traffic, such as camera, laser scanner and force streams to edge models, must be real-time feeds rather than fully complete set of data. The sensor data must arrive within 10--50~ms, a budget that 5G can already give a single stream \cite{3GPP23501}, but not dozens of hAGVs streaming at once on single uplink, where a new frame overruns a complete old one. On the other hand, a bulk traffic, such as maps, logs, recorded takeovers by foreman and model updates, must be complete but they can wait for seconds. Industrial service requirements \cite{3GPP22104} and the 5G quality-of-service framework \cite{3GPP23501} describe such flows, but a fleet adds two challenges: (1) the traffic is dominated by the uplink, because every hAGV streams its sensors to the edge; and (2) many hAGVs share one radio cell, so each new hAGV can cause others to past their guaranteed control latency. 

\subsection{Spatio-Temporal Sensing Alignment in Real Time}\label{sec:ch-sensing}
\looseness=-1
Physical AI needs to know where every hAGV, machine and person is (L2). External positioning is unavailable indoors and between concrete walls, yet a layout robot must print the floor plan at the right spot and a crane must stop when a worker walks under its load. Tracking fast machines, such as robot arms or vehicles moving at several meters per second, needs centimeter-level accuracy and an update every 100--500~$\mu$s \cite{BinShafi2026IEICE}. The radio access network itself must deliver this, and its sensing tasks run on a 1--10~ms cycle that competes with communication for the same time, spectrum and beams \cite{Gacanin2026VTM}. Timing matters as much as position because a model learns only what its data captures. For example, if a camera frame and a laser scan come from different moments, the model learns a scene that never existed. All sensor streams must therefore share one space-time synchronization base, with jitter below 1~$\mu$s, a fraction of a 4.17~$\mu$s OFDM symbol \cite{Gacanin2026VTM}. An hAGV moving at 5~m/s travels 5~$\mu$m in 1~$\mu$s, far below centimeter accuracy, but 5~mm in 1~ms, and needs to keep synchronization over \mbox{10\textsuperscript{2}--10\textsuperscript{3}} consecutive OFDM symbols \cite{Gacanin2026VTM}. eISAC, run by the FLS on each hAGV, makes this harder. This is because all radios must share the time reference base and coordinate which hAGV senses and when, without interfering with the others' links.

\subsection{Computing Efficiency}\label{sec:ch-computing}
\looseness=-1
Which model an hAGV can run depends on its type, computing and storage resources, and energy budget, from compact models on a drone or a small carrier to larger ones on a legged robot or a mobile manipulator (L3). VLA models, however, have billions of parameters \cite{Black2024pi0,Brohan2023RT2}, while on our hAGV a compact object detector alone already uses most of the on-board processor \cite{BinShafi2026IEICE}. At the edge, processing on graphics processing units (GPUs) adds 0.1--1~ms of latency, as in real-time open radio access network (Open RAN) processing, and draws 5--500~W per device \cite{Gacanin2026VTM}. A VLA model can control a robot arm in a 50~Hz robot motion control loop, yet one inference takes 73~ms on a desktop GPU and 86~ms when offloaded over wireless, so the model plans actions in chunks ahead \cite{Black2024pi0}. Importantly, split inference must also be coordinated and stay within the hAGV's energy budget. Offloading therefore helps only when the link is reliable, while most today's designs that split a model between device and cloud assume a single device rather than a fleet.

\subsection{Teaching and Training in Real Time}\label{sec:ch-learning}
\clubpenalty=0
On a real site, Physical AI models meet situations they never saw in training (L4). Therefore, people must teach an hAGV a new task on the spot, and the fleet must train on that while keep operating the task. Communications must carry the teaching session bidirectionally: (a) teleoperation commands must arrive within the guaranteed control latency, while (b) video and the robot state stream back to the foreman. In this situation, the communication link needs symmetric rather than downlink-heavy throughput. For future immersive teaching with XR and haptic feedback, this means a latency of 1~ms or below and gigabit-per-second throughput in both directions (see (L4)). Finally, computing must train at the edge while the fleet operates and delivers the updated model(s) to the hAGVs as bulk traffic that should never delay a control message.
\clubpenalty=1000

\section{Research Directions for Fully Connected Physical AI Systems}\label{sec:directions}
Fig.~\ref{fig:enablers} maps the B6G wireless technology enablers onto the limitations of Sect.~\ref{sec:challenges}. The figure shows how B6G technology enablers connect Physical AI systems on a construction site and in a production hall. The two sites are linked by order and shipment flows, while base stations in the sub-6~GHz, FR3 (7--24~GHz) and millimeter-wave (mmWave) bands connect both sites to edge computing.

\subsection{Deterministic Connectivity}\label{sec:rd-connectivity}
On the construction site of Fig.~\ref{fig:vision}, the crane and the robots need every command within a guaranteed control latency (L1), although moving concrete and steel objects dynamically block the beams. Therefore, deterministic radio access of campus network must rely on multiple bands \cite{Gacanin2026VTM}. Sub-6~GHz bands give robust coverage around concrete and steel and carry a companion control link. The centimeter-wave (cmWave) band FR3 offers wide channels with better coverage than mmWave and carries most hAGV traffic. Beamformers with phased antenna arrays aiming a fast-steerable beam at each hAGV. mmWave bands add short-range capacity for bulk transfers, such as model updates at a charging station. Fig.~\ref{fig:device} also lists sub-terahertz (sub-THz) bands as a further radio access option. In our testbed, a software-defined radio (SDR) processes up to 1~GHz of bandwidth, and its medium access control (MAC), including retransmission, runs in hardware next to the modem, so no operating system sits in the radio path with the measured station-to-station round trip is below 1~ms.

\looseness=-1
On top of such links, the MAC serves the three task-aware flows differently. Control messages travel in reserved time slots on a fixed schedule, in the spirit of configured grants \cite{3GPP38321}, ahead of all other data. Due to deterministic connectivity, streams of sensor data receive a guaranteed rate, while data frames passing their deadline are dropped rather than sent late. On the other hand, bulk data uses the remaining capacity with retransmission. A new hAGV will be admitted only if guaranteed control latency of every operating hAGV still holds. To overcome detected blockage, every control message is also sent on a short-range link, preferably in another band, and duplicates are discarded at the receiver, as in the packet duplication of 5G \cite{3GPP38323}. A blocked beam then costs no control message, while the sensor stream pauses and resumes. Importantly, a short-range communication links connect hAGVs directly with each other and with machines, bypassing the base station. A single radio hop replaces the path through a campus private network to maintain reliability.

\subsection{eISAC: Connected Embodied Sensing and Computing}\label{sec:rd-isac}
\looseness=-1
Since external positioning is poor or unavailable (L2), the eISAC extends 6G-ISAC \cite{Liu2022ISAC} from the network sensing to the sensing of connected hAGVs. This means that the hAGV that senses also computes on its measurements and shares the result over the same link. In our design, the beamformer phased antenna array that carries the data also performs sensing, so the communication beam tracks a moving hAGV or worker and the link stays stable. The same measurements compute correction of each hAGVs position. Conversely, every hAGV measures the radio channel along its path and so helps correct the network map coverage holes as the site changes. The open question is space-time resource allocation between sensing and communication under the same hAGV control loop.

\subsection{Embodied On-Device and Edge Learning}\label{sec:rd-ondevice}
On the same site, the bricklaying robot, the legged scanner and the drone must react within milliseconds, even when their link is blocked (L1). We extend the model-based network learning of \cite{Gacanin2026VTM} to embodied on-device learning, where the hAGV not only infers locally but also learns its reflexes and skills from its own actions. The FLS realizes embodied on-device learning on each hAGV and closes the reflex and skill loops without the communication link if needed. For (L4), hAGV executes the task skills taught at the edge and asks for help when it is unsure. This is the moment a person takes remote control of an hAGV or robot arm at the construction site because the robot is unsure or about to fail (i.e., foreman guiding the bricklaying robot). In this case, every takeover by a foreman becomes training data (i.e., the robot records the person's commands and its own sensor data during that control, and the edge (SLS) later learns from that recording). Each communication and computing stream is reduced by what the edge model requires and marked with its capture time. For example, the camera sends only frames in which the scene changed, the laser scanner sends one point per voxel cell, and motion samples are packed into compact binary records. The AILC learns to choose the reduction per situation: a few voxels on a known aisle or full scan when a pallet blocks it. 

Embodied on-device learning and connectivity therefore depend on each other. By sending only what the edge needs, each hAGV keeps the uplink light enough for every control message to meet its guaranteed control latency. Importantly, by closing its reflexes locally at hAGVs with short range connectivity, it keeps acting safely when the main communication link fails. The hAGV becomes an active part of the Physical AI system rather than a terminal that only consumes connectivity.

\begin{figure*}[!t]
  \centering
  \includegraphics[viewport=0 0 514.094 169.333]{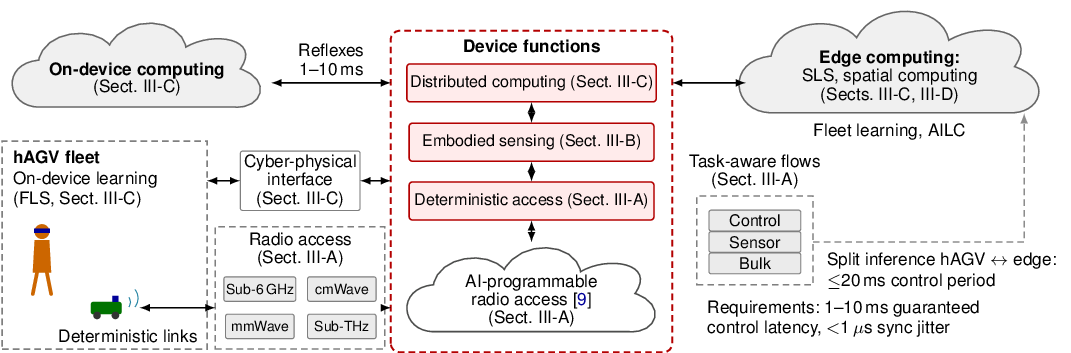}
  \caption{Connected Physical AI system architecture, from the hAGV fleet over radio access to edge computing, mapped to the research directions of Sect.~\ref{sec:directions}.}
  \label{fig:device}
\end{figure*}

At the edge, the SLS aligns the streams of every hAGV on one time base and keeps a live view of the whole Physical AI system. Overnight, it trains models on the recorded operation of the fleet. These include VLA and world models that no hAGV could host (L3). The SLS also addresses (L4), because each takeover refines the model for every bricklaying robot.

\subsection{Spatial Computing for Physical AI}\label{sec:rd-data}
On a construction site, we use spatial computing to turn the sensor data of all hAGVs into one shared, live site model of every hAGV, worker and load, so that machines can act on it safely. To build this model, spatial computing fuses camera frames, laser scans and radio-sensed positions, each stamped with its capture time, into a three-dimensional map of the site that is updated in real time (L2). Simultaneous localization and mapping (SLAM) is supported by eISAC on each hAGV to keep a local map, while \textit{dense SLAM} and scene reconstruction run at the edge, where the computing power is available \cite{Gacanin2026VTM}. 

Both maps serve the FLS/SLS models. VLA models use them to choose actions, and world models at the edge to predict their outcome. The base station can use the maps to predict blockage and steer a beam before an hAGV turns a corner (L1). The cyber-physical interface renders the dense map to show people the Physical AI system and its deviations from the BIM. The AILC uses the dense map to decide which tasks run on the hAGV and which at the edge. It also selects the data reduction for each hAGV and the task-aware flow for each message. These decisions depend on link quality, battery state, task importance and position.

The dense map also helps keep commands safe. Every command, from an SLS model or a person, passes through one robot motion and task control function that checks it against the map for collisions before an hAGV moves. Only one person or model commands an hAGV at a time, speeds are limited, and one stop overrides everything.

\section{Spatial Computing and Connectivity for Physical AI Systems}\label{sec:immersive}
With today's radio access, edge and robot platforms, a full-scale connected Physical AI system cannot be built, so we take a best-effort approach and use the testbed of \cite{BinShafi2026IEICE} to expose the current limitations at small scale.

\subsection{Example of a Self-Learning Production Hall}\label{sec:example-study}
Our second example is a production hall in 2036, where hAGV fleets and humans also collaborate. Robot arms along a conveyor assemble a product that changes every day, often one ordered by the construction site of Sect.~\ref{sec:example}. An arm on a scissor lift loads the upper deck, wheeled hAGVs carry parts between floors over ramps, and a humanoid robot handles the tasks that need two hands. None of the arms is programmed by hand. When a new part arrives, an engineer in a remote control room guides one arm once through grasping and placing the new part via the cyber-physical interface while watching the arm's work area in three dimensions. The SLS on the edge learns this move from this demonstration and from every attempt after it, and shares the skill with every arm on the line. The FLS on each arm runs the learned model, with every move checked by the control function. When a part lies where the model has never seen one, the check stops the arm, the engineer takes over, and the takeover becomes training data. The radio access gives each device its own beam and reserved slots, and the same radios sense where people are, so a device slows when someone steps into its reach.

\subsection{Connected Physical AI Systems Architecture}\label{sec:testbed}
Our testbed follows the connected Physical AI system architecture of Fig.~\ref{fig:device}. It connects hAGVs, robot arms and a mobile manipulator to edge servers over sub-6~GHz (optionally FR3) software-defined radios with in-house phased arrays. Each radio station uses a radio-frequency system-on-chip with OFDM, low-density parity-check coding and hybrid retransmission, and time-division duplexing with 5G-style frames. Each hAGV follows the platform of \cite{BinShafi2026IEICE}: a TurtleBot~4 with a Raspberry Pi~4B (four ARM Cortex-A72 cores, 4~GB of memory), an OAK-D Lite color-and-depth (RGB-D) camera and Robot Operating System (ROS)~2. The edge server has an Intel Core i9-14900HX processor, 64~GB of memory and an NVIDIA RTX~4090 Laptop GPU.

\begin{figure}[!t]
  \centering
  \includegraphics[viewport=0 0 253.534 254.639]{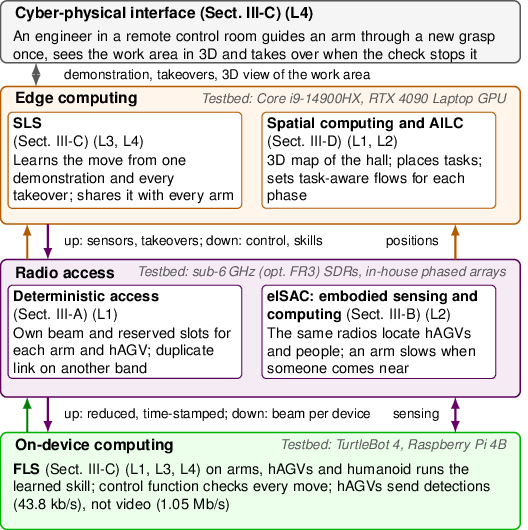}
  \caption{Architecture of the production hall example of Sect.~\ref{sec:example-study}, with the testbed hardware of each layer.}
  \label{fig:architecture}
\end{figure}

Fig.~\ref{fig:architecture} maps the architecture of Fig.~\ref{fig:device} onto the production hall of Sect.~\ref{sec:example-study} and onto our testbed: each layer, from the cyber-physical interface to on-device computing, lists its role in the example, its research direction, the limitations it addresses and the testbed hardware that implements it. Our earlier measurements on an hAGV show why hAGV-side data selection matters \cite{BinShafi2026IEICE}. Sending only the detection results needed 43.8~kb/s, while adding a compressed video stream raised this to 1.05~Mb/s, a 24-fold increase per hAGV that scales linearly with the fleet. On the hAGV, removing preprocessing overhead raised detection confidence from 71\% to 91\% at an extra 0.12~W, showing that the bottleneck was data handling, not computing power. In terms of Fig.~\ref{fig:device}, these results concern the embodied on-device learning and the sensor data selection on the hAGVs to keep the data traffic small and meet 1--10~ms guaranteed control latency over deterministic access.

\section{Conclusions}\label{sec:conclusions}
We have argued that B6G technologies are the enablers of distributed and fully connected Physical AI systems: deterministic connectivity answers (L1), eISAC together with spatial computing answers (L2), and hybrid embodied on-device and edge learning answers (L3) and, over symmetric links, (L4). Our experiments so far point to three lessons. First, guaranteed latency matters more than throughput: a fleet needs a guaranteed share of the link for control, not a faster link on average. Second, the cheapest bit is the one the hAGV does not send, so data selection belongs on the hAGV. Third, failures that come from many correct local decisions can only be seen, and fixed, by learning at the edge.

Several questions remain open on the road to B6G: how to certify safe learned control whose commands arrive over a wireless link; how eISAC stays accurate on sites whose geometry changes every day; which data a fleet should send to learn fastest at the lowest radio cost; how to balance energy across hAGV, radio and edge; and which standard interfaces let hAGVs from different makers share one radio, one control function and one data set.

\section*{Acknowledgment}
This work was partially funded by the German Federal Ministry of Research, Technology, and Space (BMFTR) within the 6GEM+ Transfer Hub, GEM-X, and VICTOR6G projects, respectively, under the grant numbers 16KIS2409K, 16KISS004K, and 16KIS2547.


\begin{IEEEbiography}[{\includegraphics[width=1in,height=1in,clip,keepaspectratio]{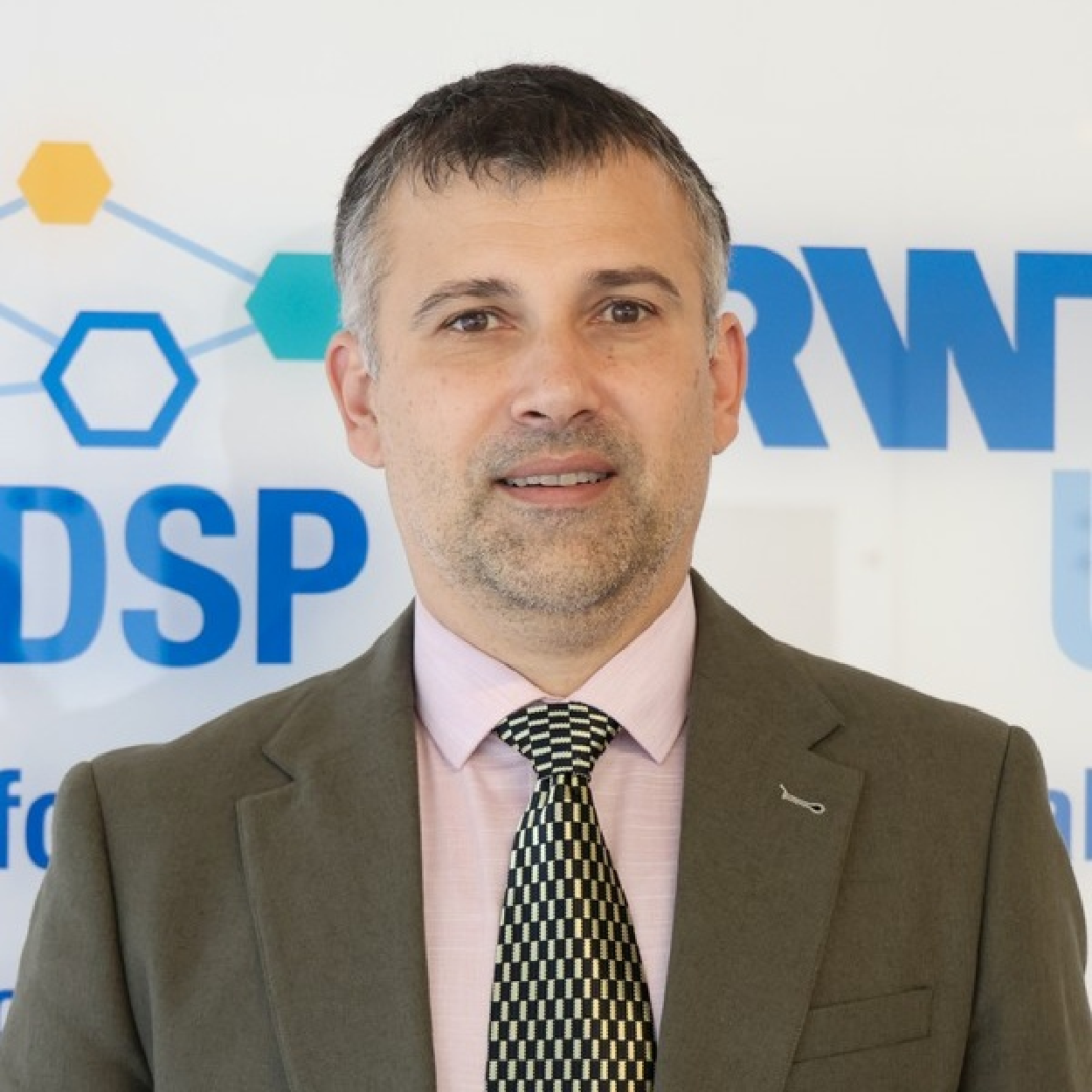}}]{Haris Ga\v{c}anin}
(F'21) received the Dipl.-Ing. degree in electrical engineering from the University of Sarajevo, Bosnia and Herzegovina, in 2000, and the Ph.D. degree from Tohoku University, Japan, in 2008. From 2008 to 2010, he was a Japan Society for the Promotion of Science Postdoctoral Fellow and an Assistant Professor at Tohoku University. In 2010, he joined Alcatel-Lucent Bell (now Nokia Bell Labs). He is currently a Chair Professor at RWTH Aachen University, Germany, where his research covers signal processing and artificial intelligence for communication engineering. He served as an IEEE VTS Distinguished Lecturer and as an Associate Editor of IEEE Communications Magazine, IEICE Transactions on Communications and IET Communications. He is a Senior Member of IEICE.
\end{IEEEbiography}

\end{document}